\documentclass[11pt]{article}
\usepackage{amsmath} 
\usepackage[english]{babel}
\usepackage{amsbsy}
\usepackage{amsfonts}
\usepackage{amssymb}
\usepackage{amsthm}
\usepackage[pdftex]{graphicx}
\usepackage[normalem]{ulem}
\usepackage{color}
\usepackage{float}
\usepackage{framed}
\usepackage[hyphens]{url}
\usepackage{mathtools}
\usepackage{color, colortbl}
\usepackage{xcolor}
\usepackage{mathrsfs}
\usepackage{geometry}
\usepackage[T1]{fontenc}
\usepackage[utf8]{inputenc}
\usepackage{authblk}
\usepackage{cases}
\usepackage[numbers]{natbib}
\usepackage{makecell}
\usepackage{algorithmic}
\usepackage{algorithm}
\usepackage{caption}
\usepackage{longtable}
\usepackage{siunitx}
\usepackage{subcaption}
\usepackage{multirow}
\usepackage{booktabs,tabularx}
\usepackage{iftex}

\usepackage{hyperref}
\hypersetup{
	colorlinks=true,
	linkcolor=blue,
	filecolor=blue,
	citecolor = blue,      
	urlcolor=cyan,
}

\usepackage{xcolor}
\usepackage{longtable,booktabs,array}
\usepackage{calc} 
\usepackage{etoolbox}

  \usepackage{selnolig}  

\title{\textbf{Collapse Threshold Analysis in Stabilizer-Free Bright Solitons
		with Attractive Cubic--Quintic Interactions}}

\author[1,2]{Ikechukwu C. Okoro \thanks{Corresponding author: Ikechukwu.Okoro@nileuniversity.edu.ng}}
\affil[1]{Physics Department, Delta State University, Abraka,
	Nigeria}
\affil[2]{Physics Department, Nile University of Nigeria,
	Abuja, Nigeria}

\author[3]{Luke O. Joel}
\affil[3]{Department of Mathematics and Applied Mathematics\\
	University of Johannesburg\\
	South Africa}
	
\author[1]{Mike O. Osiele}

\author[1]{Godfrey E. Akpojotor} \date{}

\begin{document}
	
\maketitle

\begin{abstract}
We analyze the collapse threshold of bright solitons in the
one-dimensional stabilizer-free nonlinear Schrödinger equation with
attractive cubic--quintic interactions. We use an exact rational-sech
solution, whose shape parameter \(G\) is fixed by the two couplings and
the inverse width, together with a reduced Lagrangian density approach,
and derive analytic expressions for the collapse diagnostics. The norm
of the exact soliton family increases monotonically with the inverse
width and saturates at the Townes-type critical norm
\(\mathcal{N}_{T} = 1.987\) of the one-dimensional quintic equation,
which is reached in the limit \(G \rightarrow - \frac{1}{2}\); a
plain-sech trial function (\(G = 0\)) overestimates this threshold by
0.66\%. No stationary soliton exists at or above \(\mathcal{N}_{T}\).
Direct split-step simulations confirm that the exact soliton propagates
without change of shape and that none of the simulated states with norm
below \(\mathcal{N}_{T}\) collapses. They also show that exceeding the
Townes-type critical norm is necessary rather than sufficient for
collapse. Whereas the variational model predicts collapse for every
state above the threshold, sech initial states with norms up to 1.5
times \(\mathcal{N}_{T}\) shed their excess norm as radiation and remain
localized, and collapse sets in only between 1.5 and 1.6 times
\(\mathcal{N}_{T}\).
\end{abstract}


\section{Introduction}
\label{introduction}

Bright solitons in Bose--Einstein condensates (BECs) with attractive
interactions are self-trapped matter waves whose internal structure
controls their stability against collapse. When the self-attraction
overcomes dispersion beyond a critical norm, the soliton width shrinks
to zero in a finite time, a process known as wave collapse \cite{abdullaev2001stability,desaix1991variational}.
Several studies have reported how diagnostics derived from the soliton
profile can be used to locate the collapse threshold. In attractive
condensates, the critical norm gives the maximum atom number that can be
held before collapse \cite{abdullaev2001stability}, while in the optical analogue the critical
power for self-focusing plays the same role \cite{fibich2000critical}. The variational
approach yields an effective potential and a collapse-regime parameter
that signal when self-attraction dominates dispersion \cite{desaix1991variational}. The
binding energy, which controls the self-evaporation of quantum droplets \cite{petrov2015quantum}, and the effective mass, which governs soliton motion in optical
lattices \cite{trombettoni2001discrete}, are the remaining diagnostics we derive in this work.
A related threshold manifests in coupled condensates, in which strong
nonlinear self-interaction suppresses tunneling between the potential
wells and produces macroscopic quantum self-trapping \cite{smerzi1997quantum}. Analytical approaches have also produced families of exact solitons in optical
systems with non-Kerr nonlinearities \cite{wang2023optical,tarek2025soliton}, and dispersion engineering in metamaterials offers further platforms in which such nonlinear profiles can be tailored \cite{guo2020hyperbolic}.

The cubic--quintic nonlinear Schrödinger equation (CQ-NLSE) is the
standard mean-field model for condensates with two- and three-body
interactions \cite{abdullaev2001stability,zhou2021stability}. In two and three dimensions, a competing repulsive quintic term can arrest the collapse driven by cubic self-attraction \cite{malomed2024multidimensional}. In one dimension, collapse cannot be caused by cubic attraction alone, but an attractive quintic interaction drives a critical collapse \cite{zeng2012stabilization}, and in the attractive cubic and quintic setting, no term in the model arrests it. The quintic term also makes the equation non-integrable, so variational Lagrangian methods with Gaussian or sech trial functions are the standard tools for reducing it to a few collective coordinates \cite{desaix1991variational,anderson1983variational,kivshar2003optical}. Such trial functions
are known to be inaccurate for some soliton properties, such as the
width \cite{malomed1998internal}, which motivates checking the variational description against an exact soliton profile and against direct numerical
simulation.

Most of the existing literature stabilizes attractive solitons with an
external mechanism. Collapse in attractive condensates has been studied
in a variety of systems. These systems include a static harmonic trap
with superimposed disorder \cite{abdullaev2001stability,kamel2025collapsing}, two-dimensional
attractive--attractive cubic--quintic solitons stabilized by lattice
potentials \cite{driben2008stabilization} and one-dimensional quintic and cubic--quintic solitons by spatial modulation of the quintic coupling itself \cite{zeng2012stabilization}. 
More recently, the conditions for long-lived or fully stable solitons
have been reviewed for attractive multidimensional solitons in trapping
potentials \cite{abdullaev2025attractive}. The present work considers the unstabilized attractive--attractive CQ-NLSE, so that the unhindered progression
towards collapse can be observed directly.

In this paper, we analyze the unstabilized one-dimensional
attractive--attractive CQ-NLSE. First, we use the exact bright soliton
in hybrid rational-sech form \cite{pushkarov1979self}, which blends the exponential localization of the hyperbolic secant with the algebraic degrees of
freedom of a rational function, and we prove its exactness analytically
for the whole attractive--attractive parameter space. Second, we apply a
collective-coordinate reduction of the Lagrangian density \cite{anderson1983variational} with
a sech trial function \cite{kivshar2003optical} to derive analytic expressions for the effective mass, effective potential, collapse regime parameter, critical
norm, equilibrium width and binding energy, and we use these to classify
the subcritical, critical and supercritical regimes. Third, we test the
variational predictions against direct numerical simulations of the full
equation. Throughout, ``collapse'' refers to mean-field wave collapse,
in which the soliton width shrinks to zero. In quantum foundations,
``collapse'' has a different meaning, where collapse of the
wave-function has been modeled as a dynamical bifurcation of the
wave-function width \cite{almeida2026gravitationally}. Although these two processes are physically distinct, both share the same mathematical form of reduction to the dynamics of a single width coordinate.

The remaining sections of this paper are organized as follows. Section~\ref{theoretical-formulation}
presents the mean-field CQ-NLSE, the exact rational-sech bright soliton,
and the reduced Lagrangian obtained with the sech and rational-sech
trial functions, and derives the collapse diagnostics analytically.
Section~\ref{results-and-discussion} presents the numerical results, compares them with direct simulations, and discusses the collapse signatures. Section~\ref{conclusion} summarizes our results and main contributions.

\section{Theoretical Formulation}
\label{theoretical-formulation}

\subsection{Mean-Field Cubic--Quintic Nonlinear Schrödinger Equation}
\label{mean-field-cubicquintic-nonlinear-schruxf6dinger-equation}

We consider the mean-field (MF) closure for weak coupling and large atom
number \cite{dalfovo1999theory}. The deterministic model for the condensate
wave-function \(\Psi\) is given by the well-known quasi-one-dimensional
cubic--quintic Gross--Pitaevskii equation for bosons \cite{abdullaev2001stability,zhou2021stability} in the
form,
\begin{equation}
i\frac{\partial\Psi}{\partial\tau} = - \frac{1}{2}\frac{\partial^{2}\Psi}{\partial y^{2}} + g_{1}|\Psi|^{2}\Psi + g_{2}|\Psi|^{4}\Psi,
\label{eq1}
\end{equation}
written in dimensionless units with \(\hslash = m = 1\), where lengths
are measured in units of an arbitrary reference length \(\ell\) and time
in units of \(m\ell^{2}/\hslash\). The terms on the right-hand side are
the dispersion term, the cubic term from two-body s-wave contact
interactions of strength \(g_{1}\), and the quintic term from three-body
interactions of strength \(g_{2}\). With the sign convention of Equation~\eqref{eq1},
a negative coupling is attractive, so \(g_{1} < 0\) and \(g_{2} < 0\)
are required for a self-focusing bright soliton \cite{malomed2024multidimensional,weinstein1982nonlinear}. The
present model does not include the Lee--Huang--Yang correction, which
stabilizes quantum droplets in Bose--Bose mixtures \cite{petrov2015quantum}. In real low-dimensional condensates such beyond-mean-field corrections can be
essential for stability, so the stabilizer-free model studied here
should be regarded as a mathematical idealization that isolates the
mean-field route to collapse. Both nonlinear terms originate from
interactions between the bosons themselves, not from any wave-function
collapse mechanism such as spontaneous localization.

\subsection{Exact Bright Soliton Solution}
\label{exact-bright-soliton-solution}

With \(g_{1},g_{2} < 0\) (self-focusing), the stationary ansatz is
\begin{equation}
\Psi = \Phi(y)\, e^{- i\omega\tau}.
\label{eq2}
\end{equation}
Putting this into Equation~\eqref{eq1}, we have the second-order ODE in \(\Phi\):
\begin{equation}
\omega\Phi = - \frac{1}{2}\frac{d^{2}\Phi}{dy^{2}} + g_{1}\Phi^{3} + g_{2}\Phi^{5},
\label{eq3}
\end{equation}
which, with the soliton dispersion relation \(\beta^{2} = - 2\omega\)
(\(\omega < 0\)) where \(\beta\) is the inverse width of the bound
soliton, yields
\begin{equation}
\frac{d^{2}\Phi}{dy^{2}} = \beta^{2}\Phi + 2g_{1}\Phi^{3} + 2g_{2}\Phi^{5}.
\label{eq4}
\end{equation}
Multiplying by \(\frac{d\Phi}{dy}\) and integrating with the decaying
boundary conditions \(\Phi,\frac{d\Phi}{dy} \rightarrow 0\) as
\(|y| \rightarrow \infty\), we obtain
\begin{equation}
\left( \frac{d\Phi}{dy} \right)^{2} = \beta^{2}\Phi^{2} + g_{1}\Phi^{4} + \frac{2}{3}g_{2}\Phi^{6}.
\label{eq5}
\end{equation}
Adopting the exact rational-sech ansatz \cite{pushkarov1979self}, Equation~\eqref{eq5} admits the
solution
\begin{equation}
\Phi(y) = \frac{A\, \operatorname{sech}(\beta y)}{\sqrt{1 + G{\operatorname{sech}}^{2}(\beta y)}},
\label{eq6}
\end{equation}
where
\begin{equation}
G = - \frac{1}{2} - \frac{\sqrt{3}\, g_{1}}{2\Delta},\quad\quad\Delta = \sqrt{3g_{1}^{2} - 8g_{2}\beta^{2}},\quad\quad A = \frac{\sqrt[4]{3}\,\beta}{\sqrt{\Delta}},
\label{eq7}
\end{equation}
and since \(g_{2} < 0\), \(\Delta\) is real and positive for every
inverse width \(\beta\), which makes \(\Phi(y)\) well defined for the
entire attractive--attractive range of parameters.

\subsubsection{Analytic Proof of Exactness}

Let \(u = \Phi^{2}\). Since \(u\prime = 2\Phi\Phi\prime\), multiplying
Equation~\eqref{eq5} by \(4\Phi^{2}\) gives
\begin{equation}
\left( \frac{du}{dy} \right)^{2} = 4u^{2}\left( \beta^{2} + g_{1}u + \frac{2}{3}g_{2}u^{2} \right).
\label{eq8}
\end{equation}
Let
\(D = \sqrt{g_{1}^{2} - \frac{8}{3}g_{2}\beta^{2}} = \Delta/\sqrt{3}\),
and consider
\begin{equation}
u(y) = \frac{2\beta^{2}}{\left| g_{1} \right| + D\cosh (2\beta y)}.
\label{eq9}
\end{equation}
Writing \(C = \cosh(2\beta y)\), \(S = \sinh(2\beta y)\) and
\(Q = \left| g_{1} \right| + DC\), we have
\(u\prime = - 4\beta^{3}DS/Q^{2}\), so the left-hand side of Equation~\eqref{eq8} is
\(16\beta^{6}D^{2}S^{2}/Q^{4}\). On the right-hand side, using
\(g_{1} = - \left| g_{1} \right|\),

\[4u^{2}\left( \beta^{2} + g_{1}u + \frac{2}{3}g_{2}u^{2} \right) = \frac{16\beta^{6}}{Q^{4}}\left\lbrack Q^{2} - 2\left| g_{1} \right|Q + \frac{8}{3}g_{2}\beta^{2} \right\rbrack\]
\begin{equation}
= \frac{16\beta^{6}}{Q^{4}}\left\lbrack D^{2}C^{2} - g_{1}^{2} + \frac{8}{3}g_{2}\beta^{2} \right\rbrack = \frac{16\beta^{6}}{Q^{4}}\, D^{2}\left( C^{2} - 1 \right) = \frac{16\beta^{6}D^{2}S^{2}}{Q^{4}},
\label{eq10}
\end{equation}
where the definition of \(D\) was used in the third step. The two sides
agree identically for all \(y\) and for every \(\beta > 0\), so
\(\beta\) is a free parameter of the family (with
\(\omega = - \beta^{2}/2\)) and the solution is not over-constrained.
Finally, with \(s = \operatorname{sech}(\beta y)\) and
\(\cosh(2\beta y) = \left( 2 - s^{2} \right)/s^{2}\), Equation~\eqref{eq9} becomes
\begin{equation}
u = \frac{2\beta^{2}s^{2}}{2D + s^{2}\left( \left| g_{1} \right| - D \right)} = \frac{\left( \sqrt{3}\beta^{2}/\Delta \right)s^{2}}{1 + \left( - \frac{1}{2} + \frac{\sqrt{3}\left| g_{1} \right|}{2\Delta} \right)s^{2}},
\label{eq11}
\end{equation}
which is exactly \(\Phi^{2}\) from Equations~\eqref{eq6}-\eqref{eq7}, with
\(A^{2} = \sqrt{3}\beta^{2}/\Delta\). Equation~\eqref{eq6} is therefore an exact
solution of Equation~\eqref{eq5}.

\subsubsection{Range of the Shape Parameter}

From Equation~\eqref{eq7},
\(G = - \frac{1}{2} + \frac{\sqrt{3}\left| g_{1} \right|}{2\Delta}\).
Because \(g_{2} < 0\),
\(\Delta^{2} = 3g_{1}^{2} + 8\left| g_{2} \right|\beta^{2} > 3g_{1}^{2}\),
so \(0 < \sqrt{3}\left| g_{1} \right|/(2\Delta) < \frac{1}{2}\) and
hence \(G \in \left( - \frac{1}{2},0 \right)\) for all admissible
\(g_{1},g_{2},\beta\). This guarantees \(1 + G{\operatorname{sech}}^{2}(\beta y) > 0\)
everywhere, and Equation~\eqref{eq6} is non-singular, as required for a physical
bright soliton. Since \(\Delta\) increases with \(\beta\), \(G\)
decreases monotonically from \(G \rightarrow 0\) as
\(\beta \rightarrow 0\) to \(G \rightarrow - \frac{1}{2}\) as
\(\beta \rightarrow \infty\). The value \(G = - \frac{1}{2}\) is
therefore a singular limit, reached only by an infinitely narrow
soliton.

\subsubsection{Norm of the Exact Soliton Family}

Integrating Equation~\eqref{eq9} with the standard result
\(\int_{- \infty}^{+ \infty}dx/(a + D\cosh x) = \frac{4}{\sqrt{D^{2} - a^{2}}}\arctan\sqrt{\frac{D - a}{D + a}}\)
for \(D > a > 0\), and
\(D^{2} - g_{1}^{2} = \frac{8}{3}\left| g_{2} \right|\beta^{2}\), the
norm of the exact soliton is
\begin{equation}
\mathcal{N}_{s}(\beta) = \int_{- \infty}^{+ \infty}\Phi^{2}\, dy = \sqrt{\frac{6}{\left| g_{2} \right|}}\,\arctan\sqrt{\frac{D - \left| g_{1} \right|}{D + \left| g_{1} \right|}}.
\label{eq12}
\end{equation}
Because \(D\) increases with \(\beta\), \(\mathcal{N}_{s}\) increases
monotonically from \(0\) (as \(\beta \rightarrow 0\)) to the limiting
value \(\frac{\pi}{4}\sqrt{6/\left| g_{2} \right|}\) (as
\(\beta \rightarrow \infty\), \(G \rightarrow - \frac{1}{2}\)):
\begin{equation}
\lim_{\beta \rightarrow \infty}\mathcal{N}_{s} = \frac{\pi}{2}\sqrt{\frac{3}{2\left| g_{2} \right|}} \equiv \mathcal{N}_{T}.
\label{eq13}
\end{equation}
\(\mathcal{N}_{T}\) is the norm of the ground state of the
one-dimensional quintic NLSE, which is \(L^{2}\)-critical in one
dimension; this ground state is the one-dimensional analogue of the
two-dimensional Townes soliton \cite{zeng2012stabilization}. For the quintic equation, solutions with norm below the ground-state norm cannot collapse \cite{weinstein1982nonlinear}. In the present cubic--quintic model, Equation~\eqref{eq13} shows that the norm of the stationary soliton family saturates at the same value, and the direct simulations of Section~\ref{direct-numerical-simulations} find no collapse below it. We
therefore refer to \(\mathcal{N}_{T}\) as the Townes-type critical norm.
Equation~\eqref{eq12} shows that the exact soliton family exists for every norm below
\(\mathcal{N}_{T}\) and that no stationary soliton exists at or above
it.

\subsection{Variational Reduction}
\label{variational-reduction}

The collective-coordinate reduction starts from the Lagrangian density
of the deterministic CQ-NLSE
\begin{equation}
\mathcal{L} = \frac{i}{2}\left( \Psi^{\text{*}}\Psi_{\tau} - \Psi\Psi_{\tau}^{\text{*}} \right) - \frac{1}{2}\left| \frac{\partial\Psi}{\partial y} \right|^{2} - \frac{g_{1}}{2}|\Psi|^{4} - \frac{g_{2}}{3}|\Psi|^{6},
\label{eq14}
\end{equation}
whose Euler--Lagrange equation recovers Equation~\eqref{eq1}. We employ the trial
sech ansatz \cite{kivshar2003optical,malomed2002variational},

\begin{equation}
\Psi(y,\tau) = \sqrt{\frac{\mathcal{N}}{w(\tau)}}\, \operatorname{sech}\left( \frac{y}{w(\tau)} \right)\exp\left\lbrack i\left( \alpha_{1}(\tau)y^{2} + \alpha_{2}(\tau) \right) \right\rbrack,
\label{eq15}
\end{equation}

where the collective coordinates \(w(\tau)\), \(\alpha_{1}(\tau)\),
\(\alpha_{2}(\tau)\) are the soliton width, the chirp and the overall
phase, respectively. \(\mathcal{N}\) is the norm parameter, and \(y\)
and \(\tau\) are the position along the condensate and time, both in
dimensionless units. For this ansatz, \(\int|\Psi|^{2}\, dy = 2\mathcal{N}\), so the full norm of the sech state is \(2\mathcal{N}\). We use the plain sech Equation~\eqref{eq15} rather than the exact rational-sech ansatz Equation~\eqref{eq6} as the trial function because it yields closed-form collapse diagnostics. Substituting Equation~\eqref{eq15} into Equation~\eqref{eq14} and integrating over \(y \in ( - \infty, + \infty)\) gives the reduced Lagrangian

\begin{equation}
\mathcal{L}_{eff} = - \frac{\pi^{2}}{6}\mathcal{N}\frac{d\alpha_{1}}{d\tau}w^{2} - 2\mathcal{N}\frac{d\alpha_{2}}{d\tau} - \frac{\mathcal{N}}{3w^{2}} - \frac{\pi^{2}}{3}\mathcal{N}\alpha_{1}^{2}w^{2} - \frac{2}{3}g_{1}\mathcal{N}^{2}\frac{1}{w} - \frac{16}{45}g_{2}\mathcal{N}^{3}\frac{1}{w^{2}}.
\label{eq16}
\end{equation}
Here the terms on the right-hand side of Equation~\eqref{eq16} are the chirp
(dynamic), norm, dispersion, chirp (kinetic), cubic and quintic terms,
respectively. The numerical coefficients follow from the following six
moment integrals. Writing ansatz Equation~\eqref{eq15} as \(\Psi = \sigma exp(i\theta)\),
with \(\sigma = \sqrt{\frac{\mathcal{N}}{w}}\operatorname{sech}\, u\),
\(\theta = \alpha_{1}y^{2} + \alpha_{2}\) and \(u = \frac{y}{w}\) (so
that \(dy = w\, du\)), each term of Equation~\eqref{eq16} originates from the
integrand and integral listed below and computed in Table~\ref{table1}.
Norm term:
\begin{equation}
\int_{- \infty}^{+ \infty} - \frac{d\alpha_{2}}{d\tau}\sigma^{2}\, dy = - \frac{d\alpha_{2}}{d\tau}\mathcal{N}I_{0}, \quad I_{0} = \int_{- \infty}^{+ \infty}{\operatorname{sech}}^{2}\, u\, du,
\label{eq17a}
\end{equation}Dispersion term:
\begin{equation}
\int_{- \infty}^{+ \infty} - \frac{1}{2}\left( \frac{\partial\sigma}{\partial y} \right)^{2}dy = - \left( \frac{\mathcal{N}}{2w^{2}} \right)I_{1}, \quad I_{1} = \int_{- \infty}^{+ \infty}{\operatorname{sech}}^{2}\, u\tanh^{2}u\, du,
\label{eq17b}
\end{equation}Cubic term:
\begin{equation}
\int_{- \infty}^{+ \infty} - \frac{g_{1}}{2}\sigma^{4}\, dy = - \left( \frac{g_{1}\mathcal{N}^{2}}{2w} \right)I_{2}, \quad I_{2} = \int_{- \infty}^{+ \infty}{\operatorname{sech}}^{4}\, u\, du,
\label{eq17c}
\end{equation}Quintic
term:
\begin{equation}
\int_{- \infty}^{+ \infty} - \frac{g_{2}}{3}\sigma^{6}\, dy = - \left( \frac{g_{2}\mathcal{N}^{3}}{3w^{2}} \right)I_{3}, \quad I_{3} = \int_{- \infty}^{+ \infty}{\operatorname{sech}}^{6}\, u\, du,
\label{eq17d}
\end{equation}Chirp term (dynamic) :
\begin{equation}
\int_{- \infty}^{+ \infty} - \frac{d\alpha_{1}}{d\tau}\sigma^{2}y^{2}\, dy = - \frac{d\alpha_{1}}{d\tau}\mathcal{N}w^{2}I_{4}, \quad I_{4} = \int_{- \infty}^{+ \infty}u^{2}{\operatorname{sech}}^{2}\, u\, du,
\label{eq17e}
\end{equation}Chirp term (kinetic):
\begin{equation}
\int_{- \infty}^{+ \infty} - \frac{1}{2}\sigma^{2}\left( \frac{\partial\theta}{\partial y} \right)^{2}dy = - 2\alpha_{1}^{2}\mathcal{N}w^{2}I_{4}.
\label{eq17f}
\end{equation}
With \(I_{0}\), \(I_{1}\), \(I_{2}\), \(I_{3}\) and \(I_{4}\) presented
on Table~\ref{table1} (\(G = 0\)), and these reproduce every coefficient of
Equation~\eqref{eq16}. \(\alpha_{2}(\tau)\) is a cyclic coordinate with
Euler--Lagrange equation
\(\frac{d}{d\tau}\frac{\partial\mathcal{L}_{eff}}{\partial{\dot{\alpha}}_{2}} - \frac{\partial\mathcal{L}_{eff}}{\partial\alpha_{2}} = 0\),
establishing norm conservation
\begin{equation}
\frac{d\mathcal{N}}{d\tau} = 0,
\label{eq18}
\end{equation}
while the Euler--Lagrange equation for the chirp \(\alpha_{1}(\tau)\),
\(\frac{d}{d\tau}\left( - \frac{\pi^{2}}{6}\mathcal{N}w^{2} \right) = - \frac{2\pi^{2}}{3}\mathcal{N}\alpha_{1}w^{2}\),
gives the chirp--width relation,
\begin{equation}
\alpha_{1} = \frac{1}{2w}\frac{dw}{d\tau}.
\label{eq19}
\end{equation}
This means that the chirp is proportional to the rate of change of the
soliton width; this is the standard lens relation, with the factor of 2
coming from the kinetic coefficient in the model. To substitute Equation~\eqref{eq19}
into Equation~\eqref{eq16}, note that
\({\dot{\alpha}}_{1} = \frac{\ddot{w}}{2w} - \frac{{\dot{w}}^{2}}{2w^{2}}\)
and \(\alpha_{1}^{2}w^{2} = \frac{{\dot{w}}^{2}}{4}\), where dots denote
\(d/d\tau\). The two chirp terms then combine as
\begin{equation}
- \frac{\pi^{2}\mathcal{N}}{6}w^{2}{\dot{\alpha}}_{1} - \frac{\pi^{2}\mathcal{N}}{3}\alpha_{1}^{2}w^{2} = - \frac{\pi^{2}\mathcal{N}}{12}\left( w\ddot{w} - {\dot{w}}^{2} \right) - \frac{\pi^{2}\mathcal{N}}{12}{\dot{w}}^{2} = - \frac{\pi^{2}\mathcal{N}}{12}\, w\ddot{w}.
\label{eq20}
\end{equation}
Dropping the second term of Equation~\eqref{eq16}, which is a total time derivative
because \(\mathcal{N}\) is conserved by Equation~\eqref{eq18}, we obtain the
effective Lagrangian
\begin{equation}
\mathcal{L}_{eff} = - \frac{\pi^{2}\mathcal{N}}{12}\, w\frac{d^{2}w}{d\tau^{2}} - \frac{\mathcal{N}}{3w^{2}} - \frac{2g_{1}\mathcal{N}^{2}}{3w} - \frac{16g_{2}\mathcal{N}^{3}}{45w^{2}}.
\label{eq21}
\end{equation}

\subsection{Effective Particle Model and Collapse Diagnostics}
\label{effective-particle-model-and-collapse-diagnostics}

Integrating the first term of Equation~\eqref{eq21} by parts, using
\(- w\ddot{w} = - \frac{d}{d\tau}\left( w\dot{w} \right) + {\dot{w}}^{2}\),
and discarding the total time derivative gives
\(\mathcal{L}_{eff} = \frac{\pi^{2}\mathcal{N}}{12}\left( \frac{dw}{d\tau} \right)^{2} - V_{eff}(w)\).
Since \(\mathcal{L}_{eff}\) has no explicit dependence on \(\tau\), the
Hamiltonian
\(H = \frac{dw}{d\tau}\,\frac{\partial\mathcal{L}_{eff}}{\partial(dw/d\tau)} - \mathcal{L}_{eff}\)
is conserved:
\begin{equation}
H \equiv \frac{1}{2}M\left( \frac{dw}{d\tau} \right)^{2} + V_{eff}(w),
\label{eq22}
\end{equation}
where the effective mass and effective potential can be shown,
respectively, to be
\begin{equation}
M = \frac{\pi^{2}\mathcal{N}}{6},
\label{eq23}
\end{equation}\begin{equation}
V_{eff}(w) = \frac{\mathcal{B}}{w^{2}} - \frac{2}{3}\frac{\left| g_{1} \right|\mathcal{N}^{2}}{w},
\label{eq24}
\end{equation}\begin{equation}
\mathcal{B} = \frac{\mathcal{N}}{3} - \frac{16}{45}\left| g_{2} \right|\mathcal{N}^{3}.
\label{eq25}
\end{equation}
The sign of \(\mathcal{B}\) in Equation~\eqref{eq25} describes the competition
between the dispersion pressure, \(\frac{\mathcal{N}}{3}\), and the
quintic self-focusing, at fixed \(\mathcal{N}\). Within the variational
model: i. Subcritical regime: \(\mathcal{B} > 0\). The dispersive
pressure wins at small \(w\): \(V_{eff} \rightarrow + \infty\) as
\(w \rightarrow 0\), a genuine potential minimum exists at the
equilibrium width, and the soliton is a stable, bound object.

ii. Critical regime: \(\mathcal{B} = 0\). Dispersion and quintic
focusing cancel while only the cubic interaction remains. As a result,
the potential
\(V_{eff} = - \frac{2}{3}\frac{\left| g_{1} \right|\mathcal{N}^{2}}{w}\)
has no minimum: since
\(dV_{eff}/dw = \frac{2}{3}\left| g_{1} \right|\mathcal{N}^{2}/w^{2} > 0\),
it increases monotonically with \(w\) and diverges to \(- \infty\) as
\(w \rightarrow 0^{\text{+}}\), so there is no barrier and the soliton
still collapses. Setting \(\mathcal{B} = 0\) in Equation~\eqref{eq25} gives the
quintic-dependent critical norm parameter
\begin{equation}
\mathcal{N}_{c} = \frac{1}{4}\sqrt{\frac{15}{\left| g_{2} \right|}}.
\label{eq26}
\end{equation}
iii. Supercritical regime: \(\mathcal{B} < 0\). The pressure term is
overwhelmed by the quintic self-focusing, and
\(V_{eff} \rightarrow - \infty\) as \(w \rightarrow 0\). Within the
variational model the collapse is unconditional, due to the absence of a
barrier. Because the full norm of the sech state is \(2\mathcal{N}\),
the plain-sech threshold expressed as a full norm is
\(2\mathcal{N}_{c} = \frac{1}{2}\sqrt{15/\left| g_{2} \right|}\).

Differentiating the effective potential, Equation~\eqref{eq24}, with respect to the
soliton's width,
\(dV_{eff}/dw = - 2\mathcal{B}/w^{3} + \frac{2}{3}\left| g_{1} \right|\mathcal{N}^{2}/w^{2}\),
and setting the result to zero gives the equilibrium width
\begin{equation}
w_{c} = \frac{3\mathcal{B}}{\left| g_{1} \right|\mathcal{N}^{2}} = \frac{15 - 16\left| g_{2} \right|\mathcal{N}^{2}}{15\left| g_{1} \right|\mathcal{N}},\quad\quad\mathcal{B} > 0.
\label{eq27}
\end{equation}
Here \(w_{c}\) is the equilibrium width at the minimum of \(V_{eff}\);
it exists only for \(\mathcal{B} > 0\) and shrinks to zero as
\(\mathcal{N} \rightarrow \mathcal{N}_{c}\). Putting this back into
\(V_{eff}(w)\), the binding energy at equilibrium is
\begin{equation}
V_{eff}\left( w_{c} \right) = - \frac{\left| g_{1} \right|^{2}\mathcal{N}^{4}}{9\mathcal{B}} < 0,\quad\quad\mathcal{B} > 0.
\label{eq28}
\end{equation}

\subsection{Critical Norm with Rational-Sech Trial Function}
\label{critical-norm-with-rational-sech-trial-function}

Here, we carry out the same reduction procedure implemented in
Section~\ref{variational-reduction}, with the rational-sech profile as the trial function
\begin{equation}
\Psi(y,\tau) = A(\tau)\, h\left( \frac{y}{w} \right)\exp\left\lbrack i\left( \alpha_{1}y^{2} + \alpha_{2} \right) \right\rbrack,
\label{eq29}
\end{equation}\begin{equation}
h\left( \frac{y}{w} \right) = \frac{\operatorname{sech}\left( \frac{y}{w} \right)}{\sqrt{1 + G{\operatorname{sech}}^{2}\left( \frac{y}{w} \right)}},
\label{eq30}
\end{equation}
where the width \(w\), the amplitude \(A(\tau)\) and the phase evolve,
with \(G\) fixed. At \(G = 0\), the plain-sech ansatz is recovered. Let
the full norm of \(\Psi(y,\tau)\) be
\(\mathcal{N}_{R} = \int\left| \Psi(y,\tau) \right|^{2}\, dy\). With
\(\sigma = y/w \in ( - \infty, + \infty)\) and the shape integrals
\(I_{0} = \int h^{2}\, d\sigma\) (amplitude normalization),
\(I_{1} = \int(h\prime)^{2}\, d\sigma\) (kinetic energy),
\(I_{2} = \int h^{4}\, d\sigma\) (cubic interaction),
\(I_{3} = \int h^{6}\, d\sigma\) (quintic interaction) and
\(I_{4} = \int\sigma^{2}h^{2}\, d\sigma\) (effective mass), the norm
gives \(\mathcal{N}_{R} = A^{2}wI_{0}\), which eliminates \(A(\tau)\)
through \(A^{2} = \mathcal{N}_{R}/\left( wI_{0} \right)\). Evaluating
each term of Equation~\eqref{eq14} exactly as in Equations~\eqref{eq17a}-\eqref{eq17f}, the reduced Lagrangian
for the rational-sech trial function is
\begin{equation}
\mathcal{L}_{R} = - \frac{\mathcal{N}_{R}I_{4}}{I_{0}}w^{2}{\dot{\alpha}}_{1} - \mathcal{N}_{R}{\dot{\alpha}}_{2} - \frac{\mathcal{N}_{R}I_{1}}{2I_{0}w^{2}} - \frac{2\mathcal{N}_{R}I_{4}}{I_{0}}\alpha_{1}^{2}w^{2} + \frac{\left| g_{1} \right|\mathcal{N}_{R}^{2}I_{2}}{2I_{0}^{2}w} + \frac{\left| g_{2} \right|\mathcal{N}_{R}^{3}I_{3}}{3I_{0}^{3}w^{2}},
\label{eq31}
\end{equation}
which reduces to Equation~\eqref{eq16} at \(G = 0\) with
\(\mathcal{N}_{R} = 2\mathcal{N}\). The Euler--Lagrange equation for
\(\alpha_{1}\) again gives Equation~\eqref{eq19} , and the same steps as in
Section~\ref{effective-particle-model-and-collapse-diagnostics} yield an effective mass
\(M_{R} = \mathcal{N}_{R}I_{4}/I_{0}\) and an effective potential of the
same form as Equation~\eqref{eq24}, because the dispersion and quintic terms scale as
\(\frac{1}{w^{2}}\) and the cubic term as \(\frac{1}{w}\), exactly as in
the plain-sech case. The resulting collapse regime parameter is
\begin{equation}
\mathcal{B} = \frac{\mathcal{N}_{R}I_{1}}{2I_{0}} - \frac{\left| g_{2} \right|\mathcal{N}_{R}^{3}I_{3}}{3I_{0}^{3}}.
\label{eq32}
\end{equation}
Setting \(\mathcal{B} = 0\) yields the critical norm,
\begin{equation}
\mathcal{N}_{Rc} = \sqrt{\frac{3I_{1}I_{0}^{2}}{2\left| g_{2} \right|I_{3}}}.
\label{eq33}
\end{equation}
At \(G = 0\),
\(\mathcal{N}_{Rc} = \frac{1}{2}\sqrt{15/\left| g_{2} \right|} = 2\mathcal{N}_{c}\),
i.e. the plain-sech threshold of Equation~\eqref{eq26} expressed as a full norm. At
\(G = - \frac{1}{2}\), the integrals take elementary forms (Table~\ref{table1}),
\begin{equation}
\mathcal{N}_{Rc}(G = - 1/2) = \frac{\pi}{2}\sqrt{\frac{3}{2\left| g_{2} \right|}} = \mathcal{N}_{T},
\label{eq34}
\end{equation}
which coincides with the exact limit (13) of the soliton norm. This is
the reconciliation of the two thresholds: Equations~\eqref{eq26} and \eqref{eq33} are not
different physical quantities but the same threshold computed with two
trial functions. The exact threshold is \(\mathcal{N}_{T}\), and the
plain-sech value \(2\mathcal{N}_{c}\) is an upper estimate that exceeds
it by 0.66\% for every \(g_{2}\), since
\(2\mathcal{N}_{c}/\mathcal{N}_{T} = \sqrt{10}/\pi \approx 1.0066\).

\begin{table}[htbp]
	\centering
	\caption{Computed integrals of the rational-sech ansatz and the resulting critical norms at \(g_{2} = -\frac{15}{16}\); \(\beta\) is the value at which the exact soliton in Equation~\eqref{eq6} with \(g_{1} = -1\) has the same \(G\) (from Equation~\eqref{eq7}); \(\beta = \infty\) at \(G = -\frac{1}{2}\) is the singular limit discussed in Section~\ref{exact-bright-soliton-solution}. Entries for \(G = 0\) and \(G = -\frac{1}{2}\) are given in closed form; all other entries are rounded to three decimal places. The deviation is \(\left( \mathcal{N}_{Rc} - \mathcal{N}_{T} \right)/\mathcal{N}_{T}\) with the reference value \(\mathcal{N}_{T} = 1.98692\).}
	\label{table1}
	\begin{tabular}{lllllllll}
		\hline
		\(G\) & \(\beta\) & \(I_{0}\) & \(I_{1}\) & \(I_{2}\) & \(I_{3}\) & \(I_{4}\) & \(\mathcal{N}_{Rc}\) & \makecell{Deviation \\ from \(\mathcal{N}_{T}\)} \\
		\hline
		\(0\) (plain sech) & \(0\) & \(2\) & \(2/3\) & \(4/3\) & \(16/15\) & \(\pi^{2}/6\) & \(2.000\) & \(0.66\%\) \\
		\(-0.100\) & \(0.474\) & \(2.145\) & \(0.757\) & \(1.578\) & \(1.398\) & \(1.690\) & \(1.996\) & \(0.47\%\) \\
		\(-0.200\) & \(0.843\) & \(2.318\) & \(0.874\) & \(1.903\) & \(1.891\) & \(1.741\) & \(1.993\) & \(0.30\%\) \\
		\(-0.233\) & \(1.000\) & \(2.383\) & \(0.920\) & \(2.034\) & \(2.105\) & \(1.758\) & \(1.992\) & \(0.25\%\) \\
		\(-0.300\) & \(1.449\) & \(2.530\) & \(1.030\) & \(2.353\) & \(2.662\) & \(1.797\) & \(1.990\) & \(0.15\%\) \\
		\(-0.400\) & \(3.098\) & \(2.795\) & \(1.248\) & \(3.002\) & \(3.947\) & \(1.862\) & \(1.988\) & \(0.04\%\) \\
		\(-1/2\) (Townes-type) & \(\infty\) & \(\pi\) & \(\pi/2\) & \(4\) & \(2\pi\) & \(\pi^{3}/16\) & \(1.987\) & \(0\) \\
		\hline
	\end{tabular}
\end{table}

\section{Results and Discussion}
\label{results-and-discussion}

All parameter dependence in this section enters through the analysis
presented in Section~\ref{theoretical-formulation}. We use the cubic and quintic couplings
\(g_{1} = - 1\) and \(g_{2} = - \frac{15}{16}\), respectively, such that
the critical norm parameter of Equation~\eqref{eq26} is placed at
\(\mathcal{N}_{c} = 1\), and the reduced norm
\(N = \mathcal{N}/\mathcal{N}_{c}\) determines the regime of a given
state relative to the variational collapse threshold. For these
couplings the full norm of a sech state is \(2N\), and the exact
threshold \(\mathcal{N}_{T} = 1.987\) corresponds to
\(N_{T} = \mathcal{N}_{T}/\left( 2\mathcal{N}_{c} \right) = 0.9935\).
Sections~\ref{effective-potential-and-collapse-regimes}-\ref{collapse-regime-parameter} use the closed-form plain-sech diagnostics; because the rational-sech reduction has the same structure (Section~\ref{critical-norm-with-rational-sech-trial-function}), the
corresponding results carry over with the threshold shifted by at most
0.66\%. We also take \(\omega = - 0.5\) and \(\beta = 1\), consistent
with the dispersion relation \(\beta^{2} = - 2\omega\), and an initial
width \(w_{0} = 2.5\) for the sech initial states of Section~\ref{direct-numerical-simulations}.

\subsection{Exact Soliton Profile and Verification}
\label{exact-soliton-profile-and-verification}

\begin{figure}[htbp]
	\centering
	\begin{subfigure}[t]{0.5\textwidth}
		\centering
		\includegraphics[height=1.75in]{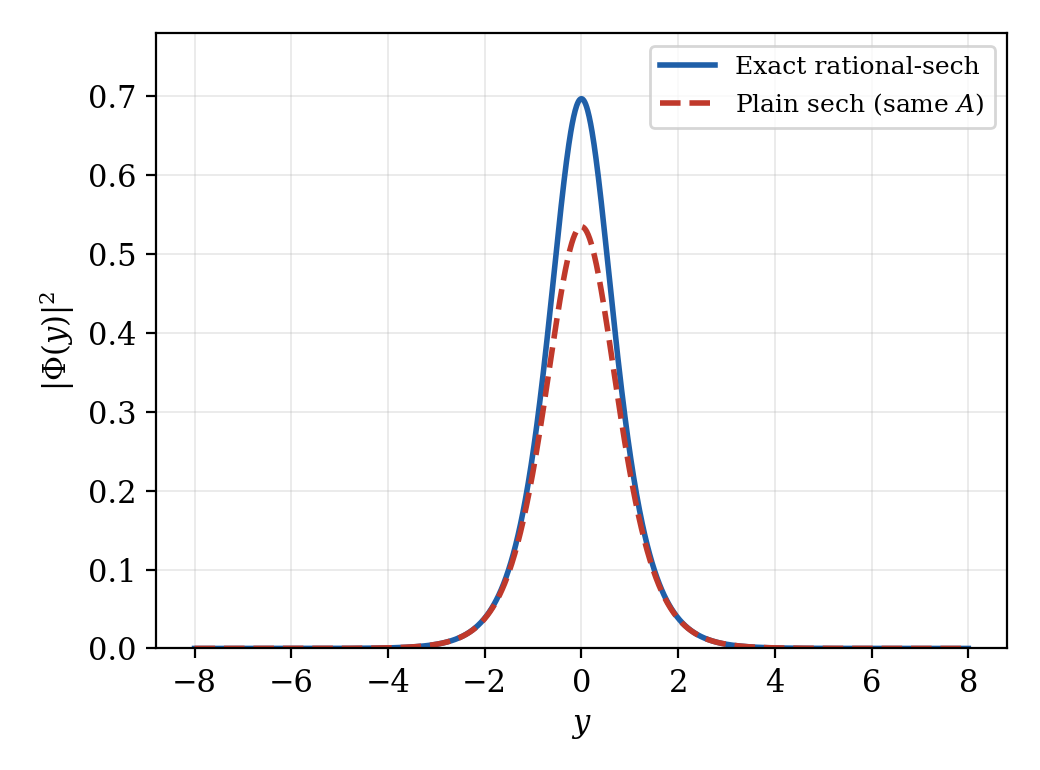}
		\caption{}
		\label{fig1a}
	\end{subfigure}%
	\begin{subfigure}[t]{0.5\textwidth}
		\centering
		\includegraphics[height=1.75in]{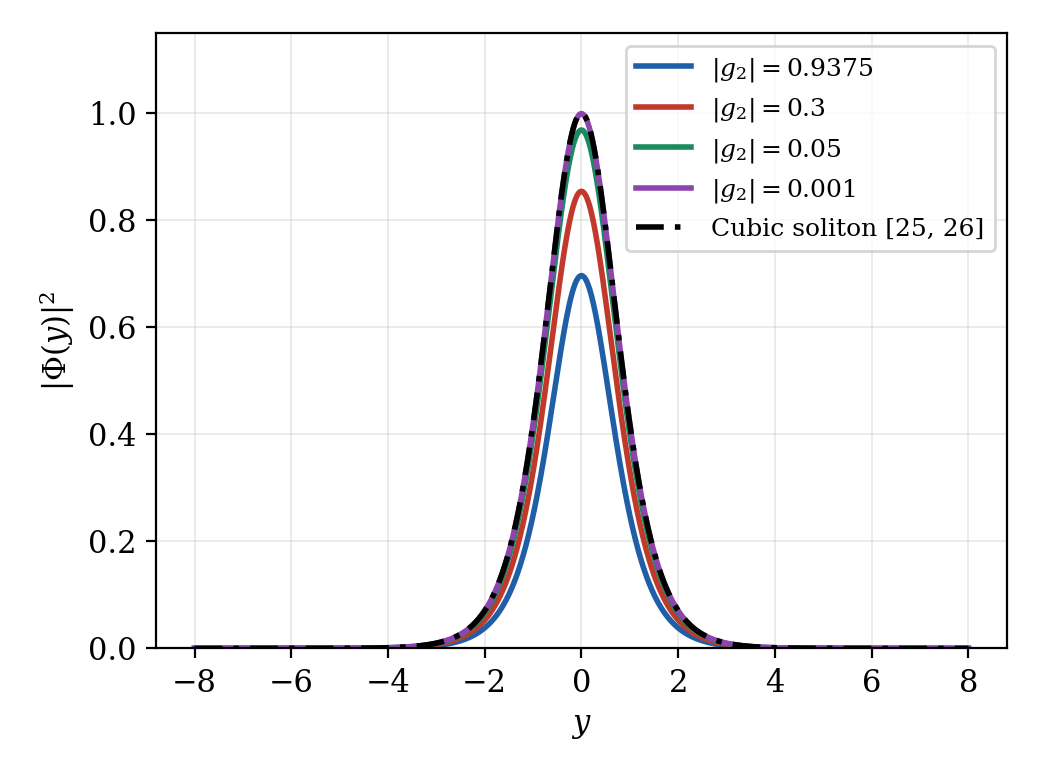}
		\caption{}
		\label{fig1b}
	\end{subfigure}
	\caption{(a) Density of the exact rational-sech versus a
		plain-sech profile of equal amplitude \(A\), for \(\beta = 1\) and
		\(g_{2} = - \frac{15}{16}\). (b) Approach of the exact density profile
		to the cubic NLSE soliton as the quintic coefficient
		\(\left| g_{2} \right| \rightarrow 0\).}
	\label{fig1}
\end{figure}

Figure~\ref{fig1a} compares the exact rational-sech profile with a plain-sech
profile that has the same amplitude parameter \(A\), for \(\beta = 1\)
and \(g_{2} = - \frac{15}{16}\). In both panels (a) and (b), the
difference between the two profiles lies solely in the core, where the
exact soliton peaks more sharply to
\(\left| \Phi(0) \right|^{2} \approx 0.70\), while the plain-sech curve
reaches only \(A^{2} = 0.53\). In Figure~\ref{fig1b}, the quintic coupling is
decreased gradually and the exact profile is set against the bright
soliton of the cubic NLSE. The size of the soliton shape parameter
shrinks monotonically to zero, from \(G = - 0.233\) at
\(\left| g_{2} \right| = 0.9375\) to \(G = - 0.0007\) at
\(\left| g_{2} \right| = 0.001\), while the amplitude \(A\) rises from
0.731 to 0.9993 over the same range.

Far from the soliton center, the density of each profile decays as
\(e^{- 2\beta|y|}\), and since \(\beta\) is set by the linear dispersion
relation \(\beta^{2} = - 2\omega\) rather than by the nonlinear terms,
both tails are identical. At the core, the attractive quintic term of
Equation~\eqref{eq5} deepens the self-trapping and pushes the peak density upward.
This deviation of the rational-sech solution from the pure sech form was
originally derived as a qualitative correction in the literature \cite{pushkarov1979self}. As \(\left| g_{2} \right| \rightarrow 0\), \(G \rightarrow 0\)
and Equation~\eqref{eq6} reduces to the classical cubic NLSE bright soliton \cite{shabat1972exact,satsuma1974b},  which the exact profile matches closely at
\(\left| g_{2} \right| = 0.001\).The exactness of Equation~\eqref{eq6} was proved
analytically in Section~\ref{exact-bright-soliton-solution}, and its dynamical stability is confirmed by direct simulation in Section~\ref{direct-numerical-simulations}.

\subsection{Effective Potential and Collapse Regimes}
\label{effective-potential-and-collapse-regimes}

\begin{figure}[htbp]
	\centering
	\includegraphics[width=0.62\textwidth]{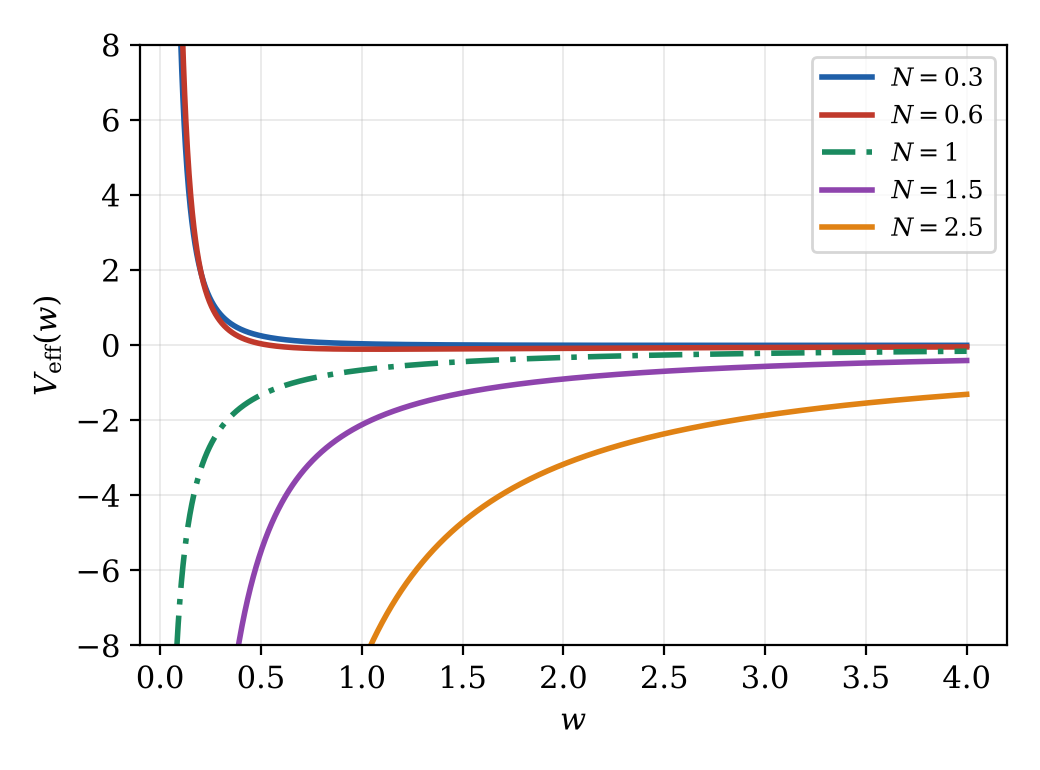}
	\caption{Effective potential \(V_{eff}(w)\) for \(N = 0.3\),
		\(0.6\), \(1.0\), \(1.5\) and \(2.5\), spanning the subcritical
		\((N < 1)\), critical \((N = 1)\) and supercritical \((N > 1)\) regimes.}
	\label{fig2}
\end{figure}

Figure~\ref{fig2} shows \(V_{eff}(w)\) for five norms: two subcritical
(\(N = 0.3\) and \(0.6\)), the critical norm (\(N = 1\)) and two
supercritical (\(N = 1.5\) and \(2.5\)). The subcritical curves rise
steeply as \(w \rightarrow 0\) and have a shallow minimum at the
equilibrium width \(w_{c}\), so the soliton is bound. When \(N = 1\) the
repulsive \(1/w^{2}\) contribution cancels exactly; as a result, the
potential minimum disappears and \(V_{eff}(w)\) decreases monotonically
to \(- \infty\) as \(w \rightarrow 0\). For supercritical \(N > 1\) the
drop is steeper still, and the confining potential barrier is lost,
which is the variational signature of unconditional collapse.

The near-coincidence of the two subcritical curves \(N = 0.3\) and
\(0.6\) at small width reflects the non-monotonic behavior of the
collapse regime parameter \(\mathcal{B}\) in Equations~\eqref{eq24} and \eqref{eq25}: for the
chosen couplings \(\mathcal{B} = N\left( 1 - N^{2} \right)/3\) increases
with \(N\) up to a maximum at \(N = 1/\sqrt{3} \approx 0.577\) and
decreases beyond it. The dispersion barrier \(\frac{\mathcal{N}}{3}\)
grows linearly in \(\mathcal{N}\), while the quintic self-focusing
\(\frac{16}{45}\left| g_{2} \right|\mathcal{N}^{3}\) grows as
\(\mathcal{N}^{3}\) and absorbs most of the gain, so \(\mathcal{B}\)
increases only from \(0.091\) at \(N = 0.3\) to \(0.128\) at \(N = 0.6\)
although \(N\) doubles. This moderately larger repulsion at \(N = 0.6\)
is offset by its stronger cubic attraction, which grows as
\(\mathcal{N}^{2}\); the two potentials therefore cross at
\(w \approx 0.21\) and remain close to each other at small widths. The
cubic attraction also makes the minimum at \(N = 0.6\)
(\(V_{eff}\left( w_{c} \right) \approx - 0.113\) at
\(w_{c} \approx 1.07\)) deeper than that at \(N = 0.3\)
(\(V_{eff}\left( w_{c} \right) \approx - 0.0099\) at
\(w_{c} \approx 3.03\)), but this difference is not obvious on the scale
of Figure~\ref{fig2}. The same three regimes appear in variational treatments of the collapse of optical pulses \cite{desaix1991variational}, which are based on the same collective-coordinate approach \cite{anderson1983variational}.

\subsection{Binding Energy near Criticality}
\label{binding-energy-near-criticality}

\begin{figure}[htbp]
	\centering
	\includegraphics[width=0.62\textwidth]{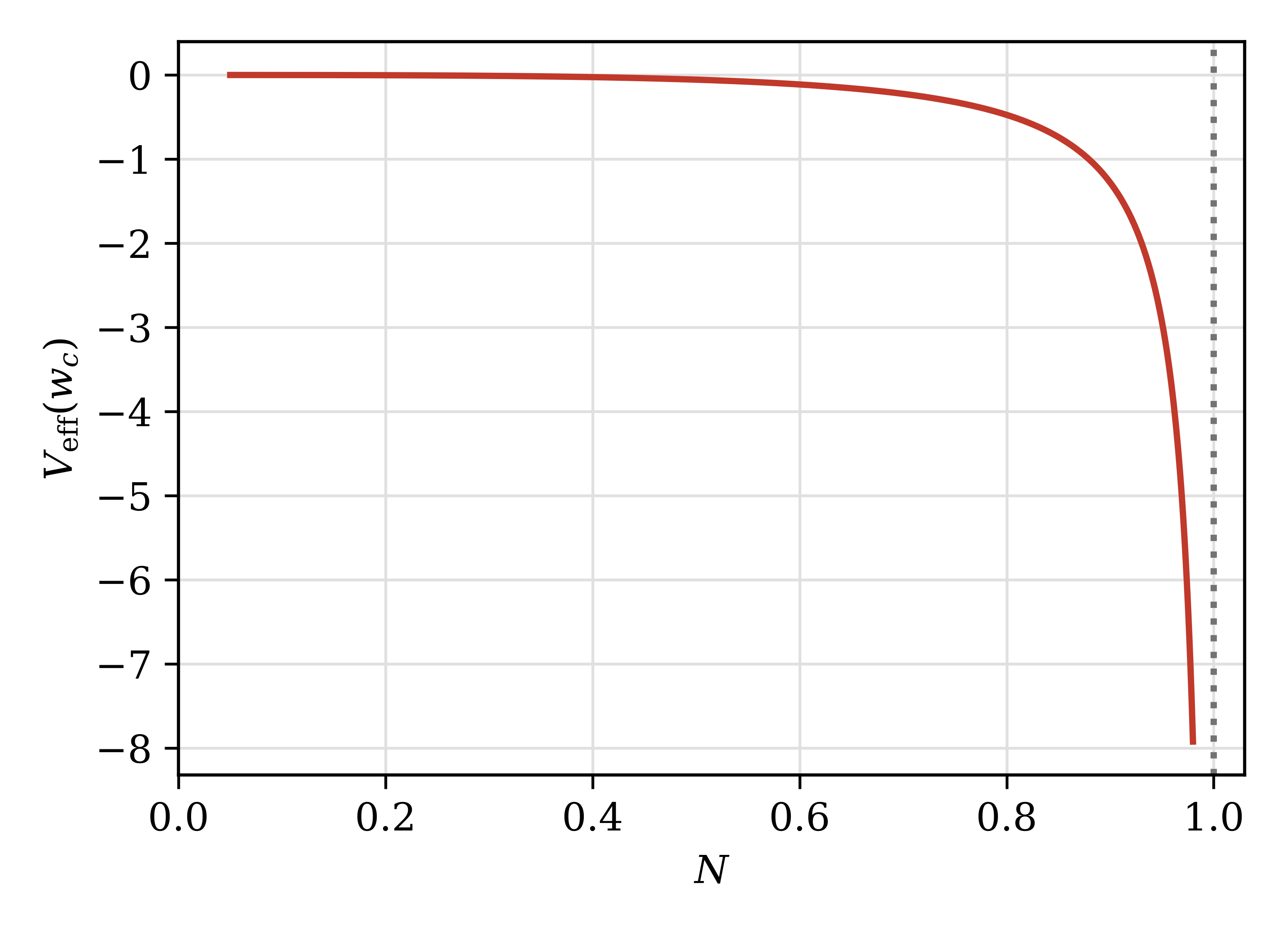}
	\caption{Soliton binding energy
		\(V_{eff}\left( w_{c} \right)\) near criticality, plotted for
		\(0 < N \leq 0.98\). The curve diverges as \(N \rightarrow 1^{-}\) (for
		example, \(V_{eff}\left( w_{c} \right) \approx - 16.2\) at \(N = 0.99\),
		see Equations~\eqref{eq25} \& \eqref{eq28}), so the plotted range is truncated before the
		divergence.}
	\label{fig3}
\end{figure}

Figure~\ref{fig3} shows the binding energy \(V_{eff}\left( w_{c} \right)\), the
depth of the effective-potential minimum, for subcritical norms. It
becomes increasingly negative with \(N\) and diverges as
\(N \rightarrow 1^{-}\), because the equilibrium width shrinks to zero
and the well deepens without bound Equations~\eqref{eq27} and~\eqref{eq28} with
\(\mathcal{B} \rightarrow 0^{\text{+}}\){]}. For \(g_{1} = - 1\) and
\(g_{2} = - \frac{15}{16}\), Equation~\eqref{eq25} gives
\(\mathcal{B} = N\left( 1 - N^{2} \right)/3\), and Equation~\eqref{eq28} reduces to
\(V_{eff}\left( w_{c} \right) = - \frac{N^{3}}{3\left( 1 - N^{2} \right)}\),
which reproduces the curve in Figure~\eqref{fig3}. Variational studies of trapped
attractive condensates likewise find that collapse sets in above a
critical number of atoms \cite{abdullaev2001stability}.

\subsection{Collapse Regime Parameter}
\label{collapse-regime-parameter}

\begin{figure}[htbp]
	\centering
	\includegraphics[width=0.62\textwidth]{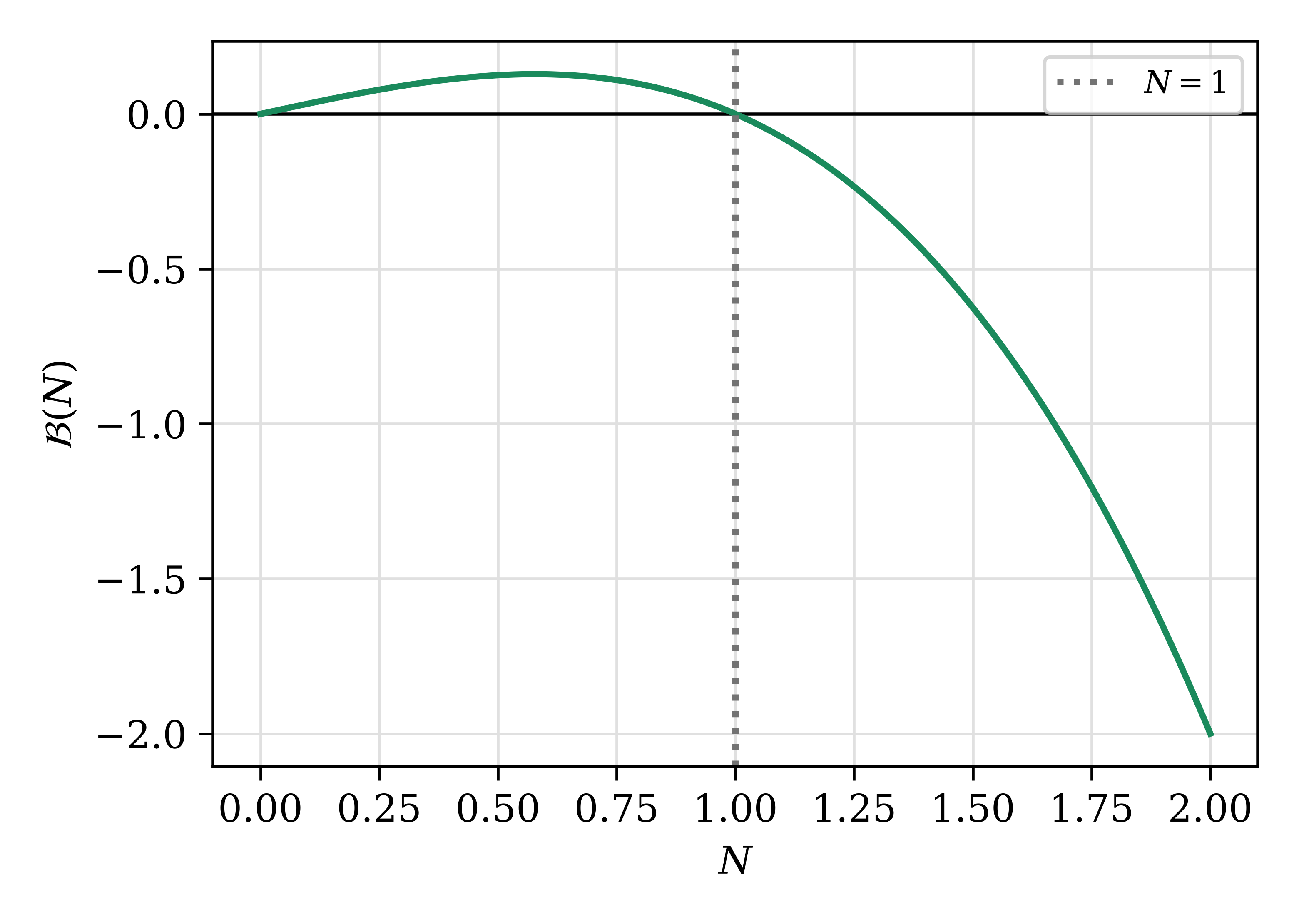}
	\caption{Collapse regime parameter \(\mathcal{B}(N)\) as a
		function of norm across subcritical \((N < 1)\), critical \((N = 1)\),
		and supercritical \((N > 1)\).}
	\label{fig4}
\end{figure}

Figure~\ref{fig4} shows the collapse regime parameter, which for the chosen
couplings is exactly
\(\mathcal{B}(N) = \frac{N\left( 1 - N^{2} \right)}{3}\). It is positive
for \(N < 1\), vanishes at \(N = 1\) and becomes increasingly negative
for \(N > 1\), so its sign separates the bound and collapse regimes
identified in Figure~\ref{fig2}. A similar role is played by the sign in the
Vakhitov--Kolokolov (VK) criterion \cite{vakhitov1973stationary}, which determines the linear
stability of stationary solitons from the sign of
\(d\mathcal{N}_{s}/d\omega\); in the convention of Equation~\eqref{eq2}, the soliton
family is VK-stable when \(d\mathcal{N}_{s}/d\omega < 0\). This
criterion can be applied quantitatively to the exact family: with
\(\omega = - \beta^{2}/2\),
\(d\mathcal{N}_{s}/d\omega = - \beta^{- 1}\, d\mathcal{N}_{s}/d\beta\),
and Equation~\eqref{eq12} shows that \(d\mathcal{N}_{s}/d\beta > 0\) for all
\(\beta\). The whole exact family is therefore VK-stable, and it
terminates at the threshold \(\mathcal{N}_{T}\) where no stationary
state exists. The two criteria thus give consistent pictures: VK
stability holds throughout the family, and the variational sign change
of \(\mathcal{B}\) marks (to within 0.66\%) the norm at which the family
ends. The difference is that the sign of \(\mathcal{B}\) comes from the
shape of the variational energy surface, not from a spectral analysis.

\subsection{Numerical Simulations}
\label{direct-numerical-simulations}

\begin{figure}[htbp]
	\centering
	\includegraphics[width=0.85\textwidth]{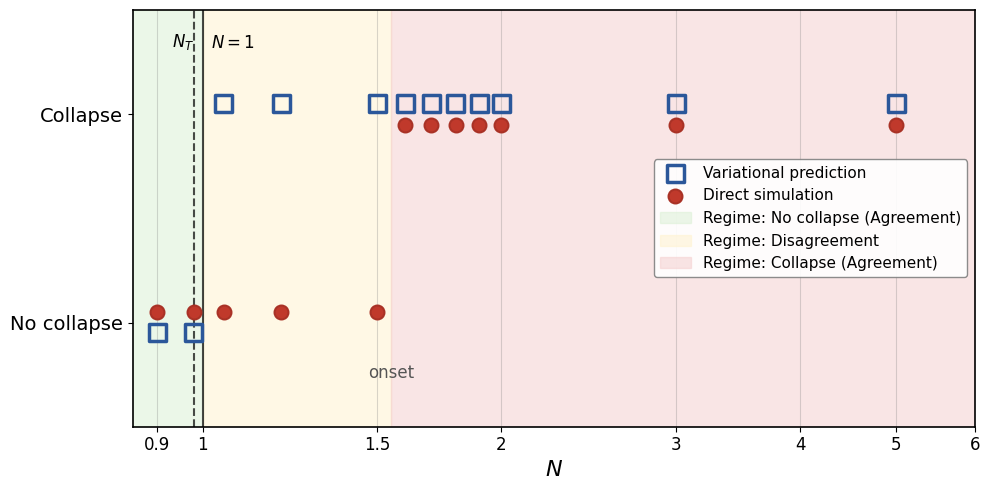}
	\caption{Comparison of the variational prediction (open blue
		squares) and the direct simulations (filled red circles) for sech
		initial states with \(w_{0} = 2.5\), \(g_{1} = - 1\) and
		\(g_{2} = - \frac{15}{16}\), plotted against the reduced norm \(N\)
		(logarithmic axis). }
	\label{fig5}
\end{figure}

To test the variational predictions, we integrated Equation~\eqref{eq1} directly with a second-order (Strang) split-step Fourier method on a periodic domain
\(y \in \lbrack - 30,30)\) with \(2^{14}\) grid points
(\(\Delta y \approx 3.7 \times 10^{- 3}\)). The nonlinear sub-step is
integrated exactly as a phase rotation, and the time step is adapted to
the peak density \(\rho_{\max}\) as
\(\Delta\tau = \min\left\lbrack 2 \times 10^{- 3},\, \frac{0.02}{\left( \left| g_{1} \right|\rho_{\max} + \left| g_{2} \right|\rho_{\max}^{2} \right)} \right\rbrack\).
A state is classified as collapsing if its peak density exceeds 100
times its initial value. Convergence was checked for representative
states (\(N = 1.2\), \(1.5\), \(2\) and \(5\) in Figure~\ref{fig5}) by repeating
the runs with \(2^{13}\) and \(2^{15}\) grid points, a four times
smaller time-step factor, and a domain twice as long; the classification
of these states is unchanged.

 Initialized with the exact profile, in Equation~\eqref{eq6}, at \(\beta = 1\) (norm \(\mathcal{N}_{s} = 1.274\) from Equation~\eqref{eq12}), the soliton propagates to \(\tau = 50\) with a maximum relative change of its density profile of \(1.5 \times 10^{- 6}\). This confirms dynamically both the exactness of the solution and its stability, in agreement with the VK analysis of Section~\ref{collapse-regime-parameter}. We then released from rest a sech profile, Equation~\eqref{eq15},  with \(\alpha_{1} = \alpha_{2} = 0\), width \(w_{0} = 2.5\) and norm parameter \(\mathcal{N} = N\mathcal{N}_{c}\),
so that the full norm is \(2N\). The outcomes are compared with the
variational prediction (collapse for every \(N > 1\)) in Figure~\ref{fig5} and
summarized in Table~\ref{table2}.

\begin{table}[htbp]
	\centering
	\caption{Summary of the collapse regimes for sech initial states with \(w_{0} = 2.5\), \(g_{1} = -1\) and \(g_{2} = -\frac{15}{16}\) (full norm \(2N\)); the individual simulated states are shown in Figure~\ref{fig5}.}
	\label{table2}
	\begin{tabular}{llll}
		\hline
		\makecell{Norm \\ range} & \makecell{Variational \\ prediction} & \makecell{Direct \\ simulation} & \makecell{Simulated \\ states (\(N\))} \\
		\hline
		\(N < N_{T}\) (full norm \(< \mathcal{N}_{T}\)) & no collapse & no collapse & 0.90, 0.98 \\
		\(N_{T} \leq N \leq 1\) & no collapse & -- & -- \\
		\(1 < N \leq 1.5\) & collapse & no collapse & 1.05, 1.2, 1.5 \\
		\(N \geq 1.6\) & collapse & collapse & 1.6--1.9, 2, 3, 5 \\
		\hline
	\end{tabular}
\end{table}

\noindent The simulation results, Figure~\ref{fig5} , together with its companion summary table, Table~\ref{table2} show notable results. No state with full norm below \(\mathcal{N}_{T}\) collapses (\(N = 0.90\) and \(0.98\)), consistent
with the exact threshold. Being above the threshold is necessary but not
sufficient for collapse. This can be observed (Figure~\ref{fig5}) sech states
with full norm between \(\mathcal{N}_{T} = 1.987\) and at least \(3.0\)
(up to \(N = 1.5\)) compress transiently (the peak density grows by
factors of 15.1 at \(N = 1.2\) and 85 at \(N = 1.5\)), then expel their
excess norm as radiation and remain localized without collapsing (at
\(N = 1.2\) the peak density settles into sustained oscillations),
whereas the variational model predicts collapse for every \(N > 1\). For
these initial states, the onset of collapse lies between \(N = 1.5\) and
\(N = 1.6\), i.e. at a full norm of \(3.0\)--\(3.2\), or 1.5--1.6 times
\(\mathcal{N}_{T}\). This is consistent with the existing result for the
critical NLSE that a norm above the ground-state norm is necessary but
not sufficient for collapse, the actual threshold depending on the
initial profile \cite{fibich2000critical,weinstein1982nonlinear}.

The disagreement shown in Figure~\ref{fig5} for \(1 < N \leq 1.5\) can be traced
to three limitations of the variational reduction. First, the trial
function, Equation~\eqref{eq15}, keeps a rigid sech shape and, through Equation~\eqref{eq18}, keeps the
whole norm \(2N\) inside the soliton at all times, so the reduced model
predicts collapse as soon as this total norm exceeds its threshold \cite{desaix1991variational,anderson1983variational}. A sech profile, however, is not a stationary state of Equation~\eqref{eq1},
instead as it compresses, it sheds part of its norm as dispersive
radiation \cite{satsuma1974b}, a loss channel that the rigid ansatz cannot
represent \cite{malomed1998internal,malomed2002variational}. Second, whether collapse occurs is decided by
the norm that remains in the contracting core, not by the initial total
norm. When the excess norm \(2N - \mathcal{N}_{T}\) is small, radiation
can reduce the core norm below \(\mathcal{N}_{T}\) \cite{weinstein1982nonlinear}; the core
then remains localized near a member of the stationary family of
Equation~\eqref{eq12}, all of which have norm below \(\mathcal{N}_{T}\). This is
consistent with the arrested compression and the sustained peak-density
oscillations observed at \(N = 1.2\). Only when the initial norm exceeds
\(\mathcal{N}_{T}\) by a sufficient margin, here by about 50--60\%, does
the core retain more than \(\mathcal{N}_{T}\) after radiating, so that
collapse proceeds. Third, a core undergoing critical collapse does not
keep a sech shape but approaches the profile of the quintic ground state \cite{moll2003self}, which corresponds to the limit \(G \rightarrow - \frac{1}{2}\) of Equation~\eqref{eq6}, so a fixed-shape reduction misrepresents the late stage of the dynamics. The two descriptions agree in the two limits where these
effects do not change the outcome: below \(\mathcal{N}_{T}\), where
neither method gives collapse, and well above it (\(N \geq 1.6\)), where
the excess norm is large enough for collapse to proceed despite
radiation. The variational model therefore locates the threshold
accurately (to within 0.66\%), but its prediction that every state above
the threshold collapses is only qualitative, and the norm at which
collapse actually sets in is expected to depend on the initial state as
well as on its norm.

\section{Conclusion}
\label{conclusion}

We have analyzed bright solitons of the unstabilized one-dimensional
cubic--quintic nonlinear Schrödinger equation with attractive two- and
three-body interactions. We proved analytically that the rational-sech
soliton is an exact solution for every inverse width \(\beta\) in the
attractive--attractive parameter space, showed that its shape parameter
lies in \(G \in \left( - \frac{1}{2},0 \right)\), and derived the norm
of the exact family in closed form. This norm increases monotonically
with \(\beta\) and saturates at the Townes-type critical norm
\(\mathcal{N}_{T} = \frac{\pi}{2}\sqrt{3/\left( 2\left| g_{2} \right| \right)}\)
of the one-dimensional quintic equation, which depends only on the
quintic coefficient. A plain-sech collective-coordinate reduction
yielded analytic expressions for the collapse threshold diagnostics; its
critical norm,
\(2\mathcal{N}_{c} = \frac{1}{2}\sqrt{15/\left| g_{2} \right|}\) as a
full norm, exceeds \(\mathcal{N}_{T}\) by 0.66\%, and the rational-sech
reduction recovers \(\mathcal{N}_{T}\) exactly in the limit
\(G \rightarrow - \frac{1}{2}\). 

In the variational sub-critical regime
the soliton is bound at a finite width, with its binding energy
diverging as the threshold is approached. Direct split-step simulations
confirmed the stability of the exact soliton and found no collapse for
the simulated states below \(\mathcal{N}_{T}\), but showed that
exceeding the threshold is necessary rather than sufficient for
collapse: sech states moderately above the threshold radiate their
excess norm instead of collapsing. These features are obtained without
the external stabilizers (traps, disorder, lattice potentials or
nonlinear lattices) used in earlier studies; the contribution of this
work is to characterize the threshold of the unstabilized model, not to
add a new stabilization mechanism.

The analysis has limitations. It is restricted to one-dimensional
mean-field theory without beyond-mean-field corrections, and the
collective-coordinate dynamics relies on a rigid trial profile, which
Section~\ref{direct-numerical-simulations} shows cannot describe the radiation of excess norm in supercritical evolution.

\bibliographystyle{unsrt}
\bibliography{references.bib}

\end{document}